\documentclass[twocolumn,aps,pra,superscriptaddress,floatfix]{revtex4-2}
\usepackage{amsfonts}
\usepackage{amsmath,amssymb}
\usepackage{mathtools}
\usepackage{extarrows}
\usepackage{bm}
\usepackage{graphicx}
\usepackage{overpic}
\usepackage{color}
\usepackage{mdframed}
\usepackage[hidelinks]{hyperref}
\allowdisplaybreaks[1]

\makeatletter

\begin{document}
\title{From local dissipation to spin polarization saturation: The role of interference in chirality-induced spin selectivity}
\author{Lyuzhou~Ye} \email{lzye@ustc.edu.cn}
\affiliation{Hefei National Research Center for Physical Sciences at the Microscale,
University of Science and Technology of China, Hefei, Anhui 230026, China}
\author{Guozhen~Zhang}
\affiliation{Hefei National Research Center for Physical Sciences at the Microscale,
University of Science and Technology of China, Hefei, Anhui 230026, China}
\affiliation{Hefei National Laboratory, University of Science and Technology of China, Hefei, Anhui 230088, China}
\author{Xiao~Zheng} 
\affiliation{Research Center for Chemical Theory \& MOE Key Laboratory of Computational
Physical Sciences \& Department of Chemistry, Fudan University, Shanghai 200438, China}
\affiliation{Hefei National Laboratory, Hefei, Anhui 230088, China}
\author{Xin~Xu} 
\affiliation{Research Center for Chemical Theory \& MOE Key Laboratory of Computational
Physical Sciences \& Department of Chemistry, Fudan University, Shanghai 200438, China}
\affiliation{Hefei National Laboratory, Hefei, Anhui 230088, China}

\date{Submitted on \today}

\begin{abstract}
Electrons passing through a chiral molecule can acquire a spin polarization
that depends on the molecule's handedness, a phenomenon known as
chirality-induced spin selectivity (CISS). Various theoretical studies have
explored the microscopic origin of CISS. However, the role of local
dissipation in spin-selective interference and its connection to the length
dependence of spin polarization remain to be clarified. We develop an
analytical theory of CISS for a tight-binding chain with collinear
spin--orbit coupling (SOC) and local dissipation. The exact solution of a
minimal three-site model shows that local dissipation modifies the
spin-independent phase difference between two transmission paths. Together
with the spin-dependent phase difference introduced by SOC, this leads to
different interference for opposite spins and can polarize an initially
unpolarized current. In a uniform chain with SOC, the same local
interference gives rise to different attenuation rates for the two spin
components. The difference between these rates determines the
characteristic length for polarization saturation. We further show that
the magnetoresistance depends on both the molecular spin selectivity and the effective injection polarization. 
Numerical calculations at finite bias and temperature reproduce the predicted
increase and gradual saturation of both spin polarization and
magnetoresistance with molecular length, even for the noncollinear SOC
configuration studied here.
\end{abstract}

\maketitle

\section{Introduction}

Chirality-induced spin selectivity (CISS) reflects the interplay between electron spin and molecular handedness, whereby electrons of one spin orientation are preferentially transmitted through a chiral molecule~\cite{naaman2019chiral,eversTheoryChiralityInduced2022,bloomChiralInducedSpin2024,naamanWhyMechanismUnderlying2026}.
Early photoelectron experiments by Naaman and Waldeck revealed spin-dependent scattering in ordered chiral films~\cite{rayAsymmetricScatteringPolarized1999}. 
Subsequent measurements resolved the spin polarization of photoelectrons transmitted through monolayers of double-stranded DNA~\cite{gohler2011spin}.
CISS-related signals have also been observed in electron transport through molecular junctions and in enantioselective adsorption on magnetic surfaces~\cite{xieSpinSpecificElectron2011,banerjee-ghoshSeparationEnantiomersTheir2018,safariSpinselectiveElectronTransport2023}.
These findings have motivated research into potential applications of CISS in molecular spintronics, magnetic enantiomer separation, and electrocatalysis, as well as in energy generation, storage, and conversion~\cite{bloomChiralInducedSpin2024,kimChiralinducedSpinSelectivity2021,qianChiralMolecularIntercalation2022a,jeonSpinselectiveTransportChiral2025,bloomUsingChiralinducedSpin2025}.

In transport measurements on chiral molecular junctions, reversing the magnetization direction of 
one electrode can change the total current at a fixed bias.
This current asymmetry increases with the molecular length in double-stranded DNA and oligopeptides~\cite{xieSpinSpecificElectron2011,mishraLengthdependentElectronSpin2020} and with the thickness of chiral polymer films, where it appears to approach saturation~\cite{bhowmickSpininducedAsymmetryReaction2022}.
Interpreting this asymmetry and its length dependence requires understanding how spin selectivity arises in the junction 
and how it builds up along the molecule.
To relate this selectivity to the measured current, one must also account for the spin-dependent coupling to the magnetic electrode~\cite{zhangAnomalousMagnetoresistanceJulliere2025}.

The microscopic origin of CISS remains under debate~\cite{eversTheoryChiralityInduced2022,bloomChiralInducedSpin2024,sarkarSpinterfaceMechanismChiralinduced2025,nuominTheoriesChiralinducedSpin,naamanWhyMechanismUnderlying2026}.
In a fully coherent two-terminal junction with a single orbital channel in each electrode, 
time-reversal symmetry and the unitarity of the scattering matrix prevent an initially unpolarized current from becoming spin-polarized~\cite{eversTheoryChiralityInduced2022}.
Coupling the molecule to additional electronic reservoirs lifts this restriction. Such reservoirs are often introduced as virtual probes to describe phenomenologically the dephasing induced by electron–electron and electron–vibration scattering~\cite{buttikerRoleQuantumCoherence1986}.
Using voltage probes carrying zero net current, Guo and Sun found that spin polarization in chiral molecules increases with molecular length and can eventually saturate~\cite{guoSpinselectiveTransportElectrons2012,guoEnhancedSpinpolarizedTransport2012,guoSpindependentElectronTransport2014,panSpinpolarizedElectronTransport2016,huSpindependentElectronTransport2020,wangTransverseSpinSelectivity2024}.
They also proposed a physical picture of CISS based
on quantum interference between different transmission paths.
In their two-path picture, spin selectivity arises from the
interplay between a spin-independent phase difference and a
spin-dependent phase difference induced by spin--orbit coupling
(SOC)~\cite{zhangAnomalousMagnetoresistanceJulliere2025}.
Fu \textit{et al.} introduced leakage probes that allow electrons to escape from the molecule.
By relaxing current conservation in the two-terminal subspace, these probes permit a finite magnetoresistance even in the linear-response regime~\cite{chenSynergyCompetitionDual2026}.
Fransson reported spin-selective transport by explicitly incorporating the on-site Coulomb repulsion within the Hubbard-I approximation~\cite{franssonChiralityinducedSpinSelectivity2019}, or electron–vibration coupling to second order~\cite{franssonChiralInducedSpin2025}.
Celada \textit{et al.} identified a nontrivial Wilson loop as a necessary condition for spin polarization under unpolarized injection~\cite{celadaWilsonLoopTool2026}.
Matityahu \textit{et al.} attributed the increase in spin polarization with molecular length to spin-dependent attenuation in the presence of leakage~\cite{matityahuSpindependentTransportChiral2016a}.

Despite these theoretical advances, two closely related questions remain to be addressed. How does local dissipation affect the spin-independent phase difference between two transmission paths and thereby give rise to spin-selective interference? How does this local interference accumulate along a molecular chain and determine the characteristic length for spin polarization saturation?

To address these questions, we develop an analytical theory of CISS
in electron transport based on a tight-binding model with collinear
SOC and leakage probes~\cite{chenSynergyCompetitionDual2026}.
We first solve a minimal three-site model with a leakage probe
coupled only to the intermediate site to elucidate how local
dissipation modifies the spin-independent phase difference
between two transmission paths.
Extending the model to a uniform molecular chain, we derive
analytical expressions for the length dependence of spin
polarization and magnetoresistance and
identify the characteristic length for polarization saturation.
Finally, numerical calculations show that the analytical theory
captures the overall length dependence of both quantities at
finite bias and temperature, even for the noncollinear SOC
configuration considered here.

\section{Minimal model and local interference mechanism}
\label{sec:local}

\begin{figure}[t]
  \centering
  \includegraphics[width=\columnwidth]{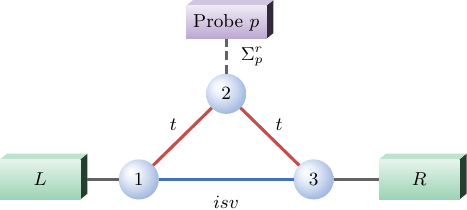}
  \caption{Minimal three-site model for CISS in electron transport.
  The left electrode $L$ (magnetic or nonmagnetic) couples to site $1$ and the nonmagnetic right electrode $R$ to site $3$. Two nearest-neighbor hops of real amplitude $t$ form the indirect path $1\to2\to3$. The direct spin--orbit hop $1\to3$ has amplitude $isv$, with $s=+1$ for spin up and $s=-1$ for spin down. The leakage probe $p$ couples only to site 2, with retarded self-energy $\Sigma_p^r=-i\Gamma_p/2$ and distribution $f_p=f_R$.}
  \label{minimal_model}
\end{figure}

To study the local path interference in CISS, we consider the minimal model in Fig.~\ref{minimal_model}.
The molecule consists of three sites coupled to two electrodes ($L$ and $R$) and a leakage probe ($p$).
Each site has one orbital of energy $\epsilon_0$. An electron can follow the path $1\to2\to3$ via two nearest-neighbor hops of real amplitude $t$ or hop directly from site 1 to site 3 via SOC. We consider collinear SOC with only a $z$ component, so the spin projection along $z$ is conserved. For $s=+1$ ($\uparrow$) and $s=-1$ ($\downarrow$), the direct hopping matrix element is $(h_s)_{31}=isv$, where $h_s$ is the molecular Hamiltonian of spin $s$, and $v$ is a real SOC parameter.
The molecular Hamiltonian is a three-site realization of
the tight-binding model considered by Celada \textit{et al.}
with collinear SOC~\cite{celadaWilsonLoopTool2026}.

The left and right electrodes couple to sites 1 and 3, respectively. The leakage probe couples only to site 2 with a linewidth $\Gamma_p$ per spin. We take the wide-band limit for all reservoirs and assume that tunneling between each reservoir and the molecule conserves spin. 
We define the total electrode linewidth as $\Gamma_\alpha = \sum_s \Gamma_{\alpha, s}$ for $\alpha = L,R$. 
The right electrode is nonmagnetic. 
When the left electrode is magnetic, we choose $M=+$ and $-$ to denote its magnetization along $+z$ and $-z$, respectively. 
Then  the signed linewidth polarization of the left electrode with respect to the fixed $z$ axis can be defined as
\begin{equation}
 \chi(M)\equiv  \frac{\Gamma_{L,\uparrow}(M)-\Gamma_{L,\downarrow}(M)}
 {\Gamma_{L,\uparrow}(M)+\Gamma_{L,\downarrow}(M)}.  
\end{equation}
Reversal of the magnetization interchanges the two spin linewidths and keeps their sum $\Gamma_L$ fixed.
We take $\chi(+)>0$ for a magnetic left electrode, so that $\chi(-)=-\chi(+)<0$. For a nonmagnetic left electrode, $\chi(+)=\chi(-)=0$.
The spin-resolved linewidths can be expressed as $\Gamma_{L,s}(M)=\frac{\Gamma_L}{2}[1+s\chi(M)]$ and $\Gamma_{R,s}=\frac{\Gamma_R}{2}$.
The probability that an electron of spin $s$ and energy $\epsilon$ is transmitted from the left to the right electrode is
\begin{equation}
 T_s(\epsilon;M)\equiv T_{R\leftarrow L,s}(\epsilon;M)
 =\frac{\Gamma_R}{2}\Gamma_{L,s}(M)|G^r_{31,s}(\epsilon;M)|^2 .
 \label{eq:end-transmission}
\end{equation}
Here, $G^r_{31,s}=\langle 3|G_s^r|1\rangle$ is the end-to-end matrix element of the retarded Green function. It sums the amplitudes for propagation between the two sites coherently. Appendix~\ref{app:multiterminal} gives the general transmission formula.
Summing over spin gives $T_{\rm tot}(\epsilon;M)=\sum_s T_s(\epsilon;M)$.

For each reservoir $\alpha=L$, $R$, $p$, the Fermi distribution is
$f_\alpha(\epsilon)=1/(e^{(\epsilon-\mu_\alpha)/k_{\rm B}T}+1)$,
where $\mu_\alpha$ is the chemical potential, $k_{\rm B}$ is
the Boltzmann constant, and $T$ is the temperature.
Following Fu \textit{et al.}~\cite{chenSynergyCompetitionDual2026},
we adopt the leakage-probe model and set $\mu_p=\mu_R$, so that
$f_p(\epsilon)=f_R(\epsilon)$.
Consequently, the contribution of the probe to the right-electrode
current, which is proportional to $f_p-f_R$, vanishes.
The net spin-$s$ current into the right electrode is then  
\begin{equation}
 I_{R,s}(M)=\frac{e}{h}\int d\epsilon\,
 T_s(\epsilon;M)[f_L(\epsilon)-f_R(\epsilon)] .
 \label{eq:leakage-current}
\end{equation}
Here, $e>0$ is the elementary charge and $h$ is Planck's constant.
The probe nevertheless modifies electron propagation through
the molecule and can draw a net current from the left electrode.
With $I_R(M)=\sum_s I_{R,s}(M)$, we define the spin polarization $P_{\uparrow\downarrow}(M)$ and the normalized magnetoresistance $P_\pm$ as
\begin{align}
 P_{\uparrow\downarrow}(M)
 &=\frac{I_{R,\uparrow}(M)-I_{R,\downarrow}(M)}
 {I_{R,\uparrow}(M)+I_{R,\downarrow}(M)}, \\
 P_\pm
 &=\frac{I_R(+)-I_R(-)}{I_R(+)+I_R(-)}.
 \label{eq:current-polarizations}
\end{align}

We take the equilibrium Fermi energy to be $\epsilon_F=0$ throughout.
At zero temperature, for a bias-independent molecular Hamiltonian, the difference of Fermi functions is
$f_L-f_R\simeq eV\delta(\epsilon-\epsilon_F)$ to first order in the bias $\mu_L-\mu_R=eV$.
We define the corresponding spectral ratios at energy $\epsilon$ as
\begin{align}
 P_{\uparrow\downarrow}^{T}(\epsilon;M)
 &=\frac{T_\uparrow(\epsilon;M)-T_\downarrow(\epsilon;M)}
 {T_\uparrow(\epsilon;M)+T_\downarrow(\epsilon;M)},  \label{eq:spectral-polarizations_ud} \\
 P_\pm^{T}(\epsilon)
 &=\frac{T_{\rm tot}(\epsilon;+)-T_{\rm tot}(\epsilon;-)}
 {T_{\rm tot}(\epsilon;+)+T_{\rm tot}(\epsilon;-)} .
 \label{eq:spectral-polarizations}
\end{align}
In the zero-temperature linear-response limit,
$P_{\uparrow\downarrow}(M)\to P_{\uparrow\downarrow}^{T}(0;M)$
and $P_\pm\to P_\pm^{T}(0)$.

We denote the local retarded Green functions by $g_{1,s}$, $g_2$, and $g_3$ when the inter-site hopping is absent,
and each site remains coupled to its reservoir, and thus
\begin{align}
 g_{1,s}&=(\epsilon-\epsilon_0+i\Gamma_{L,s}(M)/2)^{-1},\nonumber\\
 g_2&=(\epsilon-\epsilon_0+i\Gamma_p/2)^{-1} ,\nonumber\\
 g_3&=(\epsilon-\epsilon_0+i\Gamma_R/4)^{-1}. \nonumber
\end{align}
With inter-site hopping included, the end-to-end retarded Green-function matrix element is
\begin{align}
 G^r_{31,s}(\epsilon;M)  =  \frac{g_{1,s}g_3(t^2g_2 +i s v)}{\mathcal D_s}, 
 \label{eq:green}
\end{align}
where the denominator is $\mathcal D_s=1-t^2g_2(g_{1,s}+g_3)-v^2g_{1,s}g_3$.
The numerator is the coherent sum of the
amplitudes for the indirect path ($1\to2\to3$) and the direct SOC
path ($1\to3$). 
Writing the two amplitudes as
\begin{align*}
 t^2g_2 &= t^2|g_2|e^{i\phi_p},\\
 isv &= |v|e^{is\operatorname{sgn}(v)\pi/2},
\end{align*}
we obtain the phase of the indirect path relative to the direct
path, $\phi_p-s\operatorname{sgn}(v)\pi/2$. The first term is the
spin-independent propagation phase through site~2, and the second
is the spin-dependent contribution from SOC, as in the two-path
interference picture of Ref.~\cite{zhangAnomalousMagnetoresistanceJulliere2025}.

Substituting Eq.~\eqref{eq:green} into Eq.~\eqref{eq:end-transmission} gives
\begin{align}
 T_s(\epsilon;M) =
 \frac{\Gamma_{L,s}\Gamma_R}{2} \Big|\frac{g_{1,s} g_3}{\mathcal D_s}\Big|^2
\bigl[t^4|g_2|^2+v^2+2s t^2v|g_2|\sin\phi_p\bigr].
 \label{eq:path-weights}
\end{align}
Here, $\Gamma_{L,s}$, $g_{1,s}$, and $\mathcal D_s$ are evaluated at magnetization $M$,
and $\sin\phi_p=-|g_2|\Gamma_p/2$.
The prefactor outside the brackets determines the weight
of the coherent path sum for spin $s$.
The last term in brackets arises from interference between
the two transmission paths and changes sign upon spin reversal.
For example, at $\epsilon=\epsilon_0$ and $\Gamma_p>0$,
the indirect path acquires a phase $\phi_p=-\pi/2$.
For $v>0$, the direct SOC path acquires a phase $s\pi/2$.
The two paths thus interfere constructively for $s=-1$
and destructively for $s=+1$.

The spectral spin polarization of the minimal three-site model is
\begin{align}
P_{\uparrow\downarrow}^{T}(\epsilon;M)  
=\frac{\sum_s s\,\Gamma_{L,s}\big|\frac{g_{1,s}}{\mathcal D_s}\big|^2
 [t^4|g_2|^2+v^2+2s t^2v|g_2|\sin\phi_p]}
 {\sum_s \Gamma_{L,s}\big|\frac{g_{1,s}}{\mathcal D_s}\big|^2
 [t^4|g_2|^2+v^2+2s t^2v|g_2|\sin\phi_p]}.
 \label{eq:three-site-spin-polarization}
\end{align}
For a nonmagnetic left electrode, the expression reduces to
\begin{align}
 \left.P_{\uparrow\downarrow}^{T}(\epsilon;M)\right|_{\chi(M)=0}
 = -\frac{|g_2|^2 t^2v\Gamma_p}{t^4|g_2|^2+v^2}  .
 \label{eq:polarization}
\end{align}
For unpolarized injection, interference produces a nonzero $P_{\uparrow\downarrow}^{T}$ when $tv\Gamma_p\ne0$.
Removing either path makes $P_{\uparrow\downarrow}^{T}$ vanish.
As $\Gamma_p$ becomes large, the indirect path amplitude vanishes and the polarization tends to zero.

The spectral magnetoresistance for the minimal three-site model is
\begin{multline}
 P_\pm^T(\epsilon)=-\frac{|g_2|^2 t^2v\Gamma_p}{t^4|g_2|^2+v^2} 
\left.  \frac{\sum_s s\,\Gamma_{L,s}\big|\frac{g_{1,s}}{\mathcal D_s}\big|^2} {\sum_s \Gamma_{L,s}\big|\frac{g_{1,s}}{\mathcal D_s}\big|^2}
 \right|_{M=+}.
 \label{eq:three-site-magnetoresistance}
\end{multline}
The first factor is the spin polarization obtained for unpolarized injection in Eq.~\eqref{eq:polarization}.
The second measures the spin asymmetry due to coupling to the left electrode. 
This coupling also affects the electron propagation in molecule through $g_{1,s}$ and $\mathcal D_s$.

\begin{figure}[t]
 \centering
 \includegraphics[width=\columnwidth]{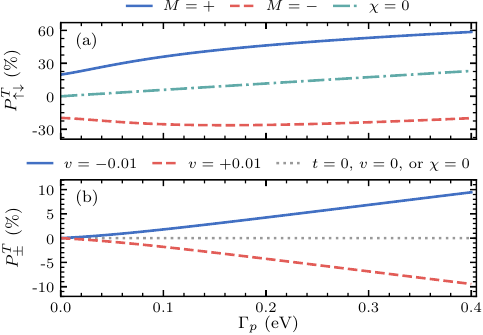}
 \caption{Spectral ratios $P_{\uparrow\downarrow}^T$ and $P_{\pm}^T$ of the three-site model at $\epsilon=\epsilon_F=0$.
 (a) $P_{\uparrow\downarrow}^{T}$ at $v=-0.01$\,eV for a nonmagnetic left electrode ($\chi=0$) and for both magnetization directions of a magnetic left electrode ($\chi(\pm) = \pm 0.5$).
 (b) $P_\pm^{T}$ at $v=\pm0.01$\,eV and $\chi(+)=0.50$. The dotted line indicates vanishing magnetoresistance for $\chi=0$, $v=0$, or $t=0$.
 Both panels use $\epsilon_0=0.20$, $t=0.13$, $\Gamma_L=0.17$, and $\Gamma_R=0.16$, in eV, except where $t=0$ is indicated.}
 \label{fig:three-site-controls}
\end{figure}

In Fig.~\ref{fig:three-site-controls}(a), the polarization for $\chi=0$ rises from zero as $\Gamma_p$ increases over the range shown. 
A finite $\Gamma_p$ gives rise to a nonzero $\sin\phi_p$, leading to a spin-dependent interference term in Eq.~\eqref{eq:path-weights}.
For a magnetic left electrode, reversing the magnetization reverses the outgoing spin polarization at $\Gamma_p=0$.
With increasing $\Gamma_p$, $P_{\uparrow\downarrow}^{T}(0;+)$ rises monotonically, whereas $P_{\uparrow\downarrow}^{T}(0;-)$ first becomes more negative and then increases.
This nonmonotonic dependence arises because leakage modifies both the interference between the paths and the spin-dependent transmission prefactors  through $\mathcal D_s$ [see Eq.~\eqref{eq:path-weights}].

In Fig.~\ref{fig:three-site-controls}(b), $P_\pm^T(\epsilon)$ vanishes at $\Gamma_p=0$, even though the magnetic electrode can polarize the transmitted current. As shown in Eq.~\eqref{eq:three-site-magnetoresistance}, a nonzero magnetoresistance requires both spin-dependent interference and unequal transmission weights for the two spins at the left electrode. Reversing the sign of $v$ reverses the signs of the interference term and the magnetoresistance. Removing either path ($t=0$ or $v=0$) eliminates the interference term, whereas a nonmagnetic left electrode gives equal spin weights,
and the dotted line represents $P_\pm^T=0$ in all three cases.

The paths in Eq.~\eqref{eq:path-weights} define a triangular loop consisting of the indirect path $1\to2\to3$ and the return link $3\to1$.
For $tv\ne0$, let $U_{j\leftarrow i}$ denote the hopping matrix from $i$ to $j$ normalized by its magnitude, 
and hence, the normalized hopping matrices are $tI_2/|t|$ for each ordinary link and $-iv\sigma_z/|v|$ for the return link.
Their ordered product gives the Wilson loop
\begin{equation}
 W_\triangle=U_{1\leftarrow3}U_{3\leftarrow2}U_{2\leftarrow1}
            =-i\,\operatorname{sgn}(v)\sigma_z ,
 \label{eq:triangle-wilson}
\end{equation}
which is nontrivial and independent of $\Gamma_p$.
Celada \textit{et al.} identified a nontrivial Wilson loop as a
necessary symmetry condition for spin polarization under unpolarized
injection~\cite{celadaWilsonLoopTool2026}.
In our minimal model, this condition is satisfied even in the
absence of local dissipation ($\Gamma_p=0$).
However, both the spin polarization for unpolarized injection
[Eq.~\eqref{eq:polarization}] and the magnetoresistance
[Eq.~\eqref{eq:three-site-magnetoresistance}] vanish in this limit.
A nontrivial Wilson loop is therefore a necessary but insufficient
condition for spin polarization.
In addition, a finite $\Gamma_p$ is required for the spin-dependent
interference term in Eq.~\eqref{eq:path-weights} to be nonzero.
This result highlights the essential role of local dissipation
in the emergence of CISS in our minimal model.

\section{Length dependence of CISS}
\label{sec:length}

We now extend the three-site model to a uniform chain of $N$ sites with collinear SOC and derive the length dependence of $P_{\uparrow\downarrow}^T$ and $P_\pm^T$. We show how local interference and spin-dependent coupling to the left electrode govern the approach to saturation.

\subsection{Accumulation of local interference in the molecule}
\label{sec:model}

\begin{figure}[t]
  \centering
  \includegraphics[width=\columnwidth]{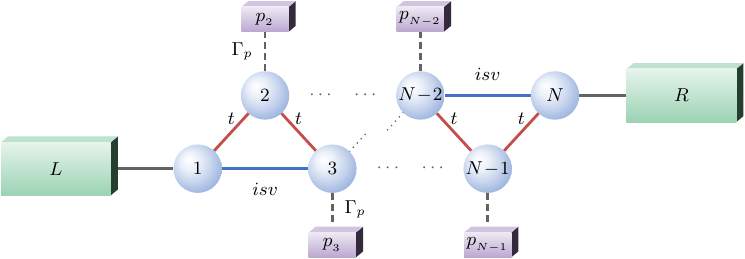}
  \caption{Uniform $N$-site extension of the model in Fig.~\ref{minimal_model}. The electrodes couple to sites 1 and $N$, and each interior site $j$ couples to a separate leakage probe $p_j$. Red and blue bonds denote nearest-neighbor hopping $t$ and next-nearest-neighbor SOC hopping $isv$, respectively.}
  \label{N_site_chain}
\end{figure}

In the $N$-site chain shown in Fig.~\ref{N_site_chain}, the nearest-neighbor
hopping amplitude $t$ and the next-nearest-neighbor SOC parameter $v$
are uniform. For any three consecutive sites, the indirect path
$j\to j+1\to j+2$ interferes with the direct SOC hop $j\to j+2$,
as in the minimal model.
The local interference of Sec.~\ref{sec:local} thus recurs along the chain. 
Only the end sites couple to the electrodes, and each interior site $j=2,\ldots,N-1$ couples to a separate probe with linewidth $\Gamma_p$ and distribution $f_{p_j}=f_R$. For uniform on-site energy $\epsilon_0$, the molecular Hamiltonian for each spin is
$h_s=\epsilon_0 +t\sum_{j=1}^{N-1}\bigl(|j+1\rangle\langle j|+\mathrm{H.c.}\bigr)   
+\sum_{j=1}^{N-2}\bigl(isv|j+2\rangle\langle j|+\mathrm{H.c.}\bigr)$.

For the extended chain, the spin-resolved transmission is given by
Eq.~\eqref{eq:end-transmission} with $G^r_{31,s}$ replaced by
$G^r_{N1,s}=\langle N|G_s^r|1\rangle$.
We define the molecular spin polarization as
\begin{equation}
 P_{\rm mol}(\epsilon,N)\equiv
 \left.P_{\uparrow\downarrow}^{T}(\epsilon;M)\right|_{\chi(M)=0},
 \label{eq:molecular-definition}
\end{equation}
which is the normalized difference between the spin-up and spin-down
transmissions into the right electrode for unpolarized injection.
The molecular polarization measures the spin selectivity that arises
from path interference in the presence of leakage. Its sign identifies
the preferentially transmitted spin. 
When $N=3$, $P_{\rm mol}(\epsilon,3)$ reduces to Eq.~\eqref{eq:polarization}.

For a fixed left-electrode linewidth $\Gamma$, the diagonal self-energies
are the same in the two spin blocks and $h_{-s}=h_s^{\mathsf T}$.
Consequently, $[G_{-s}^r(\epsilon;\Gamma)]^{-1}=\bigl([G_s^r(\epsilon;\Gamma)]^{-1}\bigr)^{\mathsf T}$
and $\det[G_{-s}^r(\epsilon;\Gamma)]^{-1}=\det[G_s^r(\epsilon;\Gamma)]^{-1}  \equiv D_N(\epsilon;\Gamma)$.
The end-to-end matrix element is exactly
\begin{equation}
 G^r_{N1,s}(\epsilon;M)
 =\frac{C_{N-1,s}}{D_N(\epsilon;\Gamma_{L,s}(M))}.
\end{equation}
The cofactor $C_{N-1,s}$ is the signed minor obtained by deleting row 1 and column $N$ from the inverse Green matrix. 
Since the diagonal elements $(1,1)$ and $(N,N)$ containing the electrode linewidths are removed, 
the cofactor is independent of both $\Gamma_{L,s}$ and $\Gamma_R$.

For a nonmagnetic left electrode, the determinant and linewidth
factors are identical for the two spins and cancel in the ratio
of the spin-resolved transmissions [see Eq.~\eqref{eq:spectral-polarizations_ud}]. 
We then have
\begin{equation}
 \operatorname{artanh}P_{\rm mol}(\epsilon,N) = \frac{1}{2} \ln \frac{T_{\uparrow}(\epsilon;M)}{T_{\downarrow}(\epsilon;M)} 
 =\ln\left|\frac{C_{N-1,\uparrow}}{C_{N-1,\downarrow}}\right|.
 \label{eq:log-ratio}
\end{equation}

At each interior site, the diagonal element of $[G_s^r(\epsilon;\Gamma)]^{-1}$ 
is $z\equiv\epsilon-\epsilon_0+i\Gamma_p/2$. 
After some algebra, we find that the cofactor satisfies the recurrence relation
\begin{equation}
 C_{m,s}=tC_{m-1,s}+isvzC_{m-2,s}-tv^2C_{m-3,s}+v^4C_{m-4,s}, \label{eq:cofactor-recurrence}
\end{equation}
with $C_{0,s}=1$, $C_{1,s}=t$, and $C_{m,s}=0$ for $m<0$. For $N=3$, we obtain $C_{2,s}=t^2+isvz$. Since $g_2=1/z$, the product $g_2C_{2,s}=g_2 t^2+isv$ recovers the sum of the two path amplitudes in Sec.~\ref{sec:local}.

To obtain the length dependence at weak SOC, we expand
Eq.~\eqref{eq:cofactor-recurrence} in $u\equiv v/t$ at fixed $m$ and $z/t$. This gives
\begin{equation}
 \frac{C_{m,s}}{t^m}
 =1+(m-1)\frac{isvz}{t^2}+O_m(u^2),\quad m\ge1 .
\end{equation}
For $m=N-1$, a single SOC hop can occur from site $j$ to site $j+2$, with $j=1,\cdots, N-2$.
Since the chain is uniform, all $N-2$ possible SOC hops contribute equally to the term linear in $v$.
Substituting this expansion into Eq.~\eqref{eq:log-ratio} and using
$\ln|1+x|=\operatorname{Re}x+O(|x|^2)$, we obtain the linear term
$(N-2)\operatorname{Re}(2ivz/t^2)=-(N-2)v\Gamma_p/t^2$.
Reversing the sign of $v$ interchanges the two spin cofactors, so
the logarithm is odd in $v$, and thus
\begin{equation}
 \operatorname{artanh}P_{\rm mol}(\epsilon,N)
 =-(N-2)\frac{v\Gamma_p}{t^2}+O\bigl((N-2)|u|^3\bigr).
 \label{eq:chain-log-expansion}
\end{equation}
When the accumulated correction $O\bigl((N-2)|u|^3\bigr)$ is sufficiently small, we obtain
\begin{equation}
 P_{\rm mol}(\epsilon,N)\simeq
 -\tanh\!\left[(N-2)\frac{v\Gamma_p}{t^2}\right].
 \label{eq:chain-tanh}
\end{equation}
The argument of the hyperbolic tangent is of order unity when $N-2\sim N_\ast=t^2/(|v|\Gamma_p)$.
At fixed $\Gamma_p>0$ and sufficiently weak SOC, 
$P_{\rm mol}\to-\operatorname{sgn}(v)$ as $N\to\infty$.
This indicates that as the chain grows longer, one spin component
gradually dominates the transmission, leading to nearly complete
molecular spin polarization.

\subsection{Influence of magnetic electrode coupling}
\label{sec:measurements}

Local path interference makes electron propagation through the molecule
spin selective. With a magnetic left electrode, spin-dependent injection
also affects the spin polarization and magnetoresistance measured at the right electrode.
We define the injection weight
$w_\Gamma$ and the effective injection polarization
$p_{\rm eff}(M)$ as
\begin{align}
 w_\Gamma &= \frac{\Gamma}{|D_N(\epsilon;\Gamma)|^2},\nonumber\\
 p_{\rm eff}(M)
 &= \frac{w_{\Gamma_{L,\uparrow}(M)}-w_{\Gamma_{L,\downarrow}(M)}}
          {w_{\Gamma_{L,\uparrow}(M)}+w_{\Gamma_{L,\downarrow}(M)}} .
 \label{eq:contact-weights}
\end{align}
The numerator of $w_\Gamma$ is the linewidth of a given spin channel
at the left electrode. The denominator accounts for the response
of the chain's Green function to the electrode coupling.
The normalized difference $p_{\rm eff}(M)$ thus measures the spin
asymmetry of injection after accounting for this response.
The spin-resolved transmission can then be written as
\begin{equation}
 T_s(\epsilon;M)=\frac{\Gamma_R}{2}\,
 w_{\Gamma_{L,s}(M)}|C_{N-1,s}|^2 .
 \label{eq:four-transmissions}
\end{equation}
The factor $|C_{N-1,s}|^2$ contains the spin selectivity produced by
interference between paths through the molecule.

To relate $p_{\rm eff}(M)$ to the linewidth polarization $\chi(M)$, we evaluate the retarded Green function
$\widetilde G_{11}^r$ at site 1 with only the left electrode disconnected.
The two spin blocks are transposes of each other and thus have the same
diagonal element $\widetilde G_{11}^r$. Reversing the sign of the SOC
interchanges the blocks, so $\widetilde G_{11}^r(-v)=\widetilde G_{11}^r(v)$.
Restoring the left-electrode linewidth $\Gamma$ gives
\begin{equation}
 D_N(\epsilon;\Gamma)
 = D_N(\epsilon;0)\bigl(1+i\Gamma\widetilde G_{11}^r/2\bigr).
\end{equation}
The common factor $|D_N(\epsilon;0)|^{-2}$ cancels from
Eq.~\eqref{eq:contact-weights}, so we can write $p_{\rm eff}(M)=\chi(M)F_N$, with
\begin{equation}
 F_N=
 \frac{1-\Gamma_L^2[1-\chi(M)^2]|\widetilde G_{11}^r|^2/16}
 {1+[1-\chi(M)^2]\bigl(
   \Gamma_L^2|\widetilde G_{11}^r|^2/16
   -\Gamma_L\operatorname{Im}\widetilde G_{11}^r/2\bigr)} .
\end{equation}
The magnetization $M$ enters $F_N$ only through $\chi(M)^2$, so
reversing the magnetization leaves this factor unchanged.
Since the dependence on $v$ enters through $\widetilde G_{11}^r$,
$F_N$ is even in $v$. In the limit of weak coupling to the left
electrode at fixed $\chi(M)$, $F_N\to1$ and $p_{\rm eff}(M)\to\chi(M)$.

Reversing the magnetization of the left electrode interchanges the two injection weights, whereas the cofactors 
$C_{N-1,\uparrow}$ and $C_{N-1,\downarrow}$ remain unchanged because they are independent of the electrode linewidths.
Substituting the corresponding transmissions into Eqs.~\eqref{eq:spectral-polarizations_ud} and \eqref{eq:spectral-polarizations}, we obtain
\begin{align}
 P_{\uparrow\downarrow}^{T}(\epsilon;M,N)
 &=\frac{P_{\rm mol}+\chi(M)F_N}
 {1+\chi(M)F_N P_{\rm mol}}, \label{eq:three-polarizations_ud} \\
 P_\pm^{T}(\epsilon,N)&=\chi(+)F_N P_{\rm mol}(\epsilon,N).
 \label{eq:three-polarizations}
\end{align}
For a nonmagnetic left electrode, $p_{\rm eff}=0$ and $P_{\uparrow\downarrow}^T=P_{\rm mol}$. 
In the absence of SOC ($v=0$) or local dissipation ($\Gamma_p=0$), $P_{\rm mol}=0$ and $P_{\uparrow\downarrow}^T=p_{\rm eff}(M)$. Thus, the spin polarization can originate from either the molecular spin selectivity or the spin-dependent injection from the left electrode.
A nonzero magnetoresistance, however, requires both a finite
effective injection polarization, $p_{\rm eff}(+)\neq 0$,
and a finite molecular spin selectivity, $P_{\rm mol}\neq 0$.

For weak SOC at fixed $N$, the even dependence of $F_N$ on $v$
gives $F_N=F_N^{(0)}+O(u^2)$, with $u=v/t$. We obtain $F_N^{(0)}$
by evaluating $\widetilde G_{11}^r$ at $v=0$.
Substituting this approximation and Eq.~\eqref{eq:chain-tanh}
into the exact expressions for the spectral ratios gives
\begin{align}
 P_{\uparrow\downarrow}^T(\epsilon;M,N)
 &\simeq
 \frac{\chi(M)F_N^{(0)}-\tanh[(N-2)v\Gamma_p/t^2]}
 {1-\chi(M)F_N^{(0)}\tanh[(N-2)v\Gamma_p/t^2]}, \label{eq:finite-contact-length_ud} \\
 P_\pm^T(\epsilon,N)
 &\simeq -\chi(+)F_N^{(0)}\tanh[(N-2)v\Gamma_p/t^2].
 \label{eq:finite-contact-length}
\end{align}

\begin{figure}[t]
 \centering
 \includegraphics[width=\columnwidth]{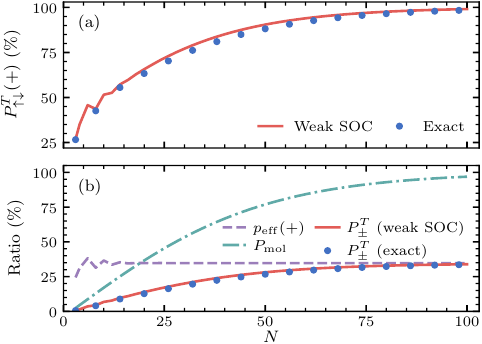}
 \caption{Length dependence of (a) $P_{\uparrow\downarrow}^T$ for
 $M=+$ and (b) $P_\pm^T$ at $\epsilon=\epsilon_F=0$.
 The solid curves represent the weak-SOC approximations in
 Eqs.~\eqref{eq:finite-contact-length_ud} and
 \eqref{eq:finite-contact-length}, respectively. The symbols denote
 the exact results calculated from the finite-chain Green functions.
 In panel (b), the dashed and dash-dotted curves show the exact
 finite-chain values of $p_{\rm eff}(+)$ and $P_{\rm mol}$, respectively.
 Their product gives the exact $P_\pm^T$.
 Both panels use $\epsilon_0=0.20$, $t=0.13$, $v=-0.01$,
 $\Gamma_L=0.17$, $\Gamma_R=0.16$, and $\Gamma_p=0.04$,
 all in eV, with $\chi(\pm)=\pm0.5$.} \label{fig:spectral-length}
\end{figure}
Figure~\ref{fig:spectral-length} shows that the weak-SOC approximations
in Eqs.~\eqref{eq:finite-contact-length_ud} and \eqref{eq:finite-contact-length} agree well
with the exact results from Eqs.~\eqref{eq:three-polarizations_ud}
and \eqref{eq:three-polarizations}.  
For short chains in panel (b), $P_{\rm mol}$ is small, so the
magnetoresistance remains small despite appreciable effective injection polarization.
For the parameters shown, both spectral ratios increase overall as
local interference contributions accumulate along the chain.
In long chains, the more slowly attenuated spin dominates transmission,
and the polarization in panel (a) approaches unity.
In panel (b), $p_{\rm eff}(+)$ varies little with $N$, and 
the subsequent increase in $P_\pm^T$ thus comes
mainly from the growth of $P_{\rm mol}$.
As $P_{\rm mol}$ approaches unity, the exact relation
$P_\pm^T=p_{\rm eff}(+)P_{\rm mol}$ shows that the magnetoresistance
approaches the long-chain value of the effective injection polarization.

\section{Testing the analytic predictions at finite bias and with noncollinear SOC}

In the preceding section, for simplicity, 
Eqs.~\eqref{eq:finite-contact-length_ud} and \eqref{eq:finite-contact-length} 
were derived within the zero-temperature linear-response limit, 
under the assumption of weak collinear SOC.
In experiments, however, transport measurements
are performed at finite bias and temperature, and the SOC can have
both longitudinal ($z$) and transverse ($x$ and $y$) components, with its orientation
varying along the molecule.
It is therefore of interest to examine to what extent our analytical
theory can predict the length dependence of $P_{\uparrow\downarrow}$
and $P_\pm$ under these more realistic conditions.

\begin{figure}[t]
 \centering
 \includegraphics[width=1.\columnwidth]{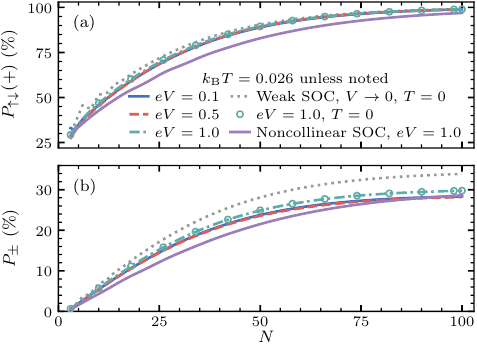}
 \caption{Length dependence of (a) $P_{\uparrow\downarrow}$ for
 $M=+$ and (b) $P_\pm$. For longitudinal SOC, the blue solid, red dashed,
 and green dash-dotted curves correspond to $eV=0.1$, $0.5$, and
 $1.0$\,eV, respectively, at $k_{\rm B}T=0.026$\,eV. The open circles
 show the results for longitudinal SOC at $eV=1.0$\,eV and $T=0$.
 The gray dotted curves show the weak-SOC predictions for
 zero-temperature linear response from Eqs.~\eqref{eq:finite-contact-length_ud}
 and \eqref{eq:finite-contact-length} at $\epsilon=\epsilon_F=0$.
 The purple solid curves correspond to the noncollinear SOC configuration
 in Eq.~\eqref{eq:vector-soc-bond} at $eV=1.0$\,eV and
 $k_{\rm B}T=0.026$\,eV. The purple and green curves have the same
 SOC magnitude $|{\bm v}|=0.01$\,eV. The remaining chain and linewidth
 parameters are the same as in Fig.~\ref{fig:spectral-length}. The reservoir
 bandwidth is $W=2.0$\,eV.}
 \label{fig:current-length}
\end{figure}

In our numerical calculations, we use Lorentzian reservoir spectral
with finite bandwidth $W$. The retarded self-energy of reservoir $\alpha$ is
$W\boldsymbol{\Gamma}_{\alpha}/[2(\epsilon-\mu_\alpha+iW)]$, where
$\boldsymbol{\Gamma}_{\alpha}$ is the linewidth matrix at the center
of the Lorentzian. We set $\mu_R=\mu_{p_j}=0$ throughout and use
$k_{\rm B}T=0.026$\,eV for the finite-temperature calculations.

To include noncollinear SOC, we retain the on-site and nearest-neighbor
terms of the uniform chain in Sec.~\ref{sec:model}. 
The longitudinal hopping
matrix $iv\sigma_z$ from site $j$ to site $j+2$ is replaced 
by $i{\bm v}_j\cdot\boldsymbol{\sigma}$, where
$\boldsymbol{\sigma}=(\sigma_x,\sigma_y,\sigma_z)$ denotes the vector
of Pauli matrices. The molecular Hamiltonian then reads
$h=\epsilon_0 I+t\sum_{j=1}^{N-1}\bigl[|j+1\rangle\langle j|\otimes I_2
+\mathrm{H.c.}\bigr]+\sum_{j=1}^{N-2}\bigl[|j+2\rangle\langle j|\otimes
(i{\bm v}_j\cdot\boldsymbol{\sigma})+\mathrm{H.c.}\bigr]$.
The SOC vector on bond $(j,j+2)$ is
\begin{equation}
 {\bm v}_j=|{\bm v}|
 \begin{pmatrix}
  -\sin\theta\cos(j\Delta\phi)\\
  \sin\theta\sin(j\Delta\phi)\\
  -\cos\theta
 \end{pmatrix},
 \quad j=1,\ldots,N-2.
 \label{eq:vector-soc-bond}
\end{equation}
For noncollinear SOC, we set $|{\bm v}|=0.01\,\mathrm{eV}$, $\theta=2/3$,
and $\Delta\phi=\pi/5$. Setting $\theta=0$ recovers the longitudinal
model with $v=-|{\bm v}|$. The linewidth matrices remain diagonal in
the fixed $z$ basis. The magnetization of the left electrode at $M=+$
defines the $+z$ direction. Both incoming spin states contribute to the
current in each outgoing spin channel of the right electrode, as given by
Eq.~\eqref{eq:spin-mixed-transmission}.

In the presence of longitudinal SOC, both $P_{\uparrow\downarrow}(+)$ and $P_{\pm}$ 
in Fig.~\ref{fig:current-length} increase with $N$, 
gradually approaching saturation across all three bias voltages. 
The calculated length dependence of the magnetoresistance is qualitatively consistent with 
experimental measurements in DNA and oligopeptide junctions, 
as well as in chiral polymer films~\cite{xieSpinSpecificElectron2011,mishraLengthdependentElectronSpin2020,bhowmickSpininducedAsymmetryReaction2022}.
At the largest $N$, the spin polarization approaches unity, in close agreement with 
the weak-SOC linear-response result derived from Eq.~\eqref{eq:finite-contact-length_ud}. 
However, the finite-bias magnetoresistance remains below the linear-response prediction
obtained from Eq.~\eqref{eq:finite-contact-length}.
The two ratios involve different combinations of transmissions
integrated over the bias window and can therefore deviate from the 
linear-response results. 
At $eV=1.0$\,eV, the open circles
($T=0$) nearly coincide with the green dash-dotted curves
($k_{\rm B}T=0.026$\,eV) in both panels. Thus, the temperature change 
has little effect on either ratio at this bias.

At $eV=1.0$\,eV and $k_{\rm B}T=0.026$\,eV, the green dash-dotted
and purple solid curves show the length dependence of
$P_{\uparrow\downarrow}(+)$ and $P_{\pm}$ for longitudinal and
noncollinear SOC, respectively.
For the same SOC magnitude, both current ratios are smaller for
noncollinear SOC, with the largest differences at intermediate chain
lengths. Both ratios tend to level off at the largest $N$ shown.
To understand the slower increase in $P_{\uparrow\downarrow}(+)$ and $P_{\pm}$  
with noncollinear SOC, we recall that the
characteristic length for polarization saturation derived in
Sec.~\ref{sec:length} is inversely proportional to $|v_z|$.
At fixed SOC strength $|{\bm v}|$, introducing transverse
SOC components reduces $|v_z|$ from $|{\bm v}|$ to
$|{\bm v}|\cos\theta$, which tends to slow the buildup of
molecular spin polarization.
The transverse components also allow spin-flip hopping,
which can further modify the length dependence of both
quantities.

As shown in Fig.~\ref{fig:current-length}, the analytical expressions derived 
for weak collinear SOC in the zero-temperature linear-response limit 
provide reasonable predictions for both the length dependence 
and the magnitudes of $P_{\uparrow\downarrow}(+)$ and $P_{\pm}$ at finite bias and temperature. 
Notably, this holds even for the noncollinear SOC configuration considered here. 
These results demonstrate the broad applicability of our analytical theory beyond its original derivation conditions.

\section{Conclusion}

We have developed an analytical theory of CISS in molecular transport with collinear SOC and local leakage. The exact three-site solution shows that leakage from the intermediate site changes the relative phase of the direct and indirect hopping paths. The paths then interfere differently for the two spins. In a uniform chain with weak SOC, this interference causes the two spin components to decay at different rates. The more slowly decaying component dominates transmission in long chains, and the molecular spin polarization approaches saturation over a length scale of $t^2/(|v|\Gamma_p)$ sites. The spectral magnetoresistance is the product of the molecular spin selectivity and the effective injection polarization of the left electrode. 
For the collinear and noncollinear SOC configurations studied, the numerically calculated spin polarization and magnetoresistance increase with chain length and gradually saturate at finite bias and temperature, in qualitative agreement with the analytical predictions.

These results may guide experiments on controlling CISS through molecular structure and coupling to the environment, with potential applications in molecular spintronics and spin-selective electrocatalysis. 
In our model, leakage probes provide a phenomenological description of dissipation that can arise from electronic correlations
and molecular vibrations. To clarify how each process affects CISS, we are working to include electron--electron interactions and electron--vibration coupling explicitly in a many-body theory of quantum transport.

\begin{acknowledgments}

The authors are grateful for the funding support from the Quantum Science and Technology -- National Science and Technology Major Project (Grant Nos.\ 2021ZD0303301, 2021ZD0303303 and 2021ZD0303306), 
the National Natural Science Foundation of China (Grant Nos.\ 22393910 and 22425301), the Chinese Academy of Sciences (Grant No.\ XDB1300001), and the Fundamental Research Funds for the Central Universities (Grant No.\ WK9990000169).

\end{acknowledgments}

\appendix

\section{Transmission probability and electric current}
\label{app:multiterminal}

For the $N$-site chain in Sec.~\ref{sec:length}, the linewidth matrix
of reservoir $\alpha$ is $\boldsymbol{\Gamma}_{\alpha,s}=i(\Sigma_{\alpha,s}^r-\Sigma_{\alpha,s}^a)$.
In the wide-band limit, the retarded self-energies $\Sigma_{\alpha,s}^r$ are
\begin{align}
 \Sigma_{L,s}^r(M)&=-\frac{i}{2}\Gamma_{L,s}(M)|1\rangle\langle1| \\
 \Sigma_{R,s}^r &=-\frac{i}{4}\Gamma_R|N\rangle\langle N| \\
 \Sigma_{p,s}^r &=-\frac{i}{2}\Gamma_p\sum_{j=2}^{N-1}|j\rangle\langle j|.  
\end{align}
The molecular Green functions are $G_s^r(\epsilon;M)=[\epsilon I-h_s-\Sigma_{L,s}^r(M) - \Sigma_{R,s}^r - \Sigma_{p,s}^r]^{-1}$ and $G_s^a=(G_s^r)^\dagger$.
For spin channel $s$, the transmission from reservoir $\beta$ to reservoir $\alpha$ is
\begin{equation}
 T_{\alpha\leftarrow\beta,s}(\epsilon;M)
 =\operatorname{Tr}[
 \boldsymbol{\Gamma}_{\alpha,s}G_s^r
 \boldsymbol{\Gamma}_{\beta,s}G_s^a],
 \label{eq:transmission}
\end{equation}
where the trace runs over the molecular sites. For electrodes coupled to the first and last sites, this expression reduces to Eq.~\eqref{eq:end-transmission} with the corresponding end-to-end Green-function matrix element.
For each conserved spin channel, probability conservation requires equal total transmission into and out of each reservoir. The spin-summed current into $\alpha$ is therefore
\begin{equation}
 I_\alpha =\frac{e}{h}\int d\epsilon
 \sum_{\beta\ne\alpha}T_{\alpha\leftarrow\beta}(f_\beta-f_\alpha),
 \label{eq:current}
\end{equation}
where $T_{\alpha\leftarrow\beta}$ includes both spin channels. Applying this expression to each spin at $\alpha=R$ and setting $f_{p_j}=f_R$ for all probes gives Eq.~\eqref{eq:leakage-current}.

With finite transverse SOC, the end-to-end Green function block $G^r_{N1}$ is a $2\times2$ matrix in the spin basis defined by the electrode magnetization axis. The transmission into a given spin channel of the right electrode is
\begingroup
\setlength{\abovedisplayskip}{7pt}
\setlength{\belowdisplayskip}{7pt}
\begin{equation}
\begin{split}
 T_{R\leftarrow L,s'}(\epsilon;M)
 &= \Gamma_{R,s'}(\epsilon)
 \sum_{s=\uparrow,\downarrow}\Gamma_{L,s}(\epsilon;M)\\
 &\quad\times\big|[G^r_{N1}(\epsilon;M)]_{s's}\big|^2 .
\end{split}
\label{eq:spin-mixed-transmission}
\end{equation}
\endgroup
The sum includes both spin-conserving and spin-flip transmission channels.
Both spin states in reservoir $\alpha$ have the same Fermi function $f_\alpha(\epsilon)$.
Since $f_{p_j}=f_R$ for every leakage probe, only the term proportional to $f_L-f_R$ contributes to the right-electrode current. The current in the outgoing spin channel $s'$ then follows from Eq.~\eqref{eq:leakage-current} with the transmission given by Eq.~\eqref{eq:spin-mixed-transmission}.

\bibliographystyle{apsrev4-2}
\bibliography{ref}

\end{document}